\documentclass[prl,twocolumn,showpacs,superscriptaddress]{revtex4-2}
\usepackage{graphicx}
\usepackage{mathrsfs}
\usepackage{dcolumn}
\usepackage{bm}
\usepackage{amsmath}
\usepackage{amsfonts}
\usepackage{color}
\usepackage{array}
\usepackage{makecell}
\usepackage{booktabs}
\usepackage{amssymb}
\usepackage{hyperref}
\hypersetup{hypertex=true,
	colorlinks=true,
	linkcolor=blue,
	anchorcolor=blue,
	citecolor=blue}

\begin{document}

\title{Charge-Transfer-Induced Superconductivity and Electric-Field-Driven Topological Superconducting Transition in van der Waals Heterostructure TbCl/ZrNCl}

\author{Zhiliang Wang} % d202480140@hust.edu.cn
\affiliation{Wuhan National High Magnetic Field Center $\&$ School of Physics, Huazhong University of Science and Technology, Wuhan 430074, China}
\author{Yongheng Ge} % d202380116@hust.edu.cn
\affiliation{Wuhan National High Magnetic Field Center $\&$ School of Physics, Huazhong University of Science and Technology, Wuhan 430074, China}
\author{Ziyi Chen} % M202470259@hust.edu.cn
\affiliation{Wuhan National High Magnetic Field Center $\&$ School of Physics, Huazhong University of Science and Technology, Wuhan 430074, China}
\author{Jinyu Zou}
\email[e-mail address: ]{jyzou@hust.edu.cn}
\affiliation{Wuhan National High Magnetic Field Center $\&$ School of Physics, Huazhong University of Science and Technology, Wuhan 430074, China}
\affiliation{Hubei Fundamental Research Center for Physics, Wuhan, 430074, China}
\affiliation{Institute for Quantum Science and Engineering, Huazhong University of Science and Technology, Wuhan, 430074, China}
\author{Gang Xu}
\email[e-mail address: ]{gangxu@hust.edu.cn}
\affiliation{Wuhan National High Magnetic Field Center $\&$ School of Physics, Huazhong University of Science and Technology, Wuhan 430074, China}
\affiliation{Hubei Fundamental Research Center for Physics, Wuhan, 430074, China}
\affiliation{Institute for Quantum Science and Engineering, Huazhong University of Science and Technology, Wuhan, 430074, China}
\affiliation{Wuhan Institute of Quantum Technology, Wuhan, 430074, China}

\begin{abstract}
	Realizing chiral topological superconductivity and its hallmark Majorana zero modes is a central goal in condensed-matter physics and topological quantum computation. Here we propose a Van der Waals heterostructure composed of the nondoped quantum anomalous Hall monolayer TbCl and the experimentally identified superconductor ZrNCl. This design is advantageous to overcome the problem of interfacial complexity, which have impeded progress in prior attempts. Using first-principles calculations, we characterize the topological band structure and reveal that the spontaneous charge transfer from TbCl to ZrNCl induces superconductivity in the heterostructure. By calculating the Bogoliubov-de Gennes Chern number, the electric-field-dependent superconducting topological phase diagram is established. A perpendicular electric field can drive the topologica transition from the $|\mathcal{N}|=2$ phase to the $|\mathcal{N}|=1$ phase that hosts a single chiral Majorana edge mode. Our results identify TbCl/ZrNCl as an intrinsic, atomically flat, and electrically tunable platform for chiral topological superconductivity and Majorana physics.
\end{abstract}

\maketitle

\renewcommand\thesection{\Roman{section}}

%\section{INTRODUCTION}

\textit{Introduction}---Majorana zero modes (MZMs) are zero-energy quasiparticle excitations that are their own antiparticles and can emerge as spatially separated states at the boundaries or topological defects of topological superconductors~\cite{read2000paired,kitaev2001unpaired,ivanov2001non}. Owing to their non-Abelian braiding statistics and the associated nonlocal encoding of quantum information, MZMs provide a promising route toward fault-tolerant topological quantum computation, making the realization of topological superconductivity (TSC) a central goal of condensed-matter physics~\cite{nayak2008non,alicea2012new,beenakker2013search,sarma2015majorana,flensberg2021engineered}. The paradigmatic setting for TSC is spinless $p$-wave pairing, exemplified by the one-dimensional Kitaev chain and the two-dimensional (2D) chiral $p_x+ip_y$ superconductor~\cite{read2000paired,kitaev2001unpaired,ivanov2001non}. However, intrinsic $p$-wave superconductivity is exceedingly rare, motivating extensive efforts to realize TSC through alternative approaches. These efforts broadly include the search for intrinsic superconductors hosting nontrivial band topology~\cite{xu2016topological,wang2026multiple}, as well as the engineering of effective topological pairing by coupling conventional $s$-wave superconductivity to strong spin-orbit coupling (SOC), magnetism, or topological electronic structures~\cite{fu2008superconducting,lutchyn2010majorana,hu2024chiral,oreg2010helical,nadj2014observation,alicea2012new,beenakker2013search,sato2017topological,qi2010chiral,wang2015chiral}. Prominent examples include topological insulator/superconductor interfaces~\cite{fu2008superconducting}, semiconductor/superconductor heterostructures~\cite{lutchyn2010majorana,oreg2010helical}, magnetic atomic chains on superconducting substrates~\cite{nadj2014observation}, and quantum anomalous Hall insulator (QAHI) /superconductor hybrids~\cite{qi2010chiral,wang2015chiral}.

Among these engineered approaches, coupling a QAHI to a conventional $s$-wave superconductor provides a promising route to 2D chiral topological superconductivity. Because the QAH state intrinsically breaks time-reversal symmetry and hosts chiral edge states without requiring external magnetic field, superconductivity is more likely to survive when pairing order is introduced. The resulting system is described by a class-D Bogoliubov--de Gennes (BdG) Hamiltonian and can enter a chiral TSC phase with $|\mathcal{N}|=1$, characterized by a single chiral MZM~\cite{qi2010chiral,wang2015chiral,schnyder2008classification}. Such topologically protected propagating MZM exhibits advantages in the movement and braiding, thus provides an ideal platform for the further construction and manipulation of topological qubits~\cite{hogl2020chiral,lian2018topological,beenakker2019deterministic}.

In recent years, QAHI/superconductor heterostructures have attracted much interests and inspired efforts on experiments of magnetic-doped $(\mathrm{Bi,Sb})_2\mathrm{Te}_3/\mathrm{Nb}$~\cite{huang2018disorder,kayyalha2020absence,uday2025non,shen2020spectroscopic,uday2024induced}. These experiments demonstrate substantial progress in inducing and probing superconductivity in QAH systems, but have not yet provided conclusive evidence for a chiral TSC phase. The underline hardship is that these platforms predominantly rely on magnetically doped topological insulators, where disorder degrades the homogeneity and robustness of the QAH state~\cite{liu2023magnetic,qi2020origin,tagay2024electrodynamics} and complicates the unambiguous identification of MZM~\cite{huang2018disorder,kayyalha2020absence}. In addition, defective interfaces in QAHI/superconductor heterostructures reduce the interfacial transparency and thereby weaken the superconducting proximity effect~\cite{uday2024induced}. These limitations motivate
many efforts on undoped stoichiometric QAHI/superconductor heterostructure with an atomically flat interface.

In this work, we propose to utilize the van der Waals (vdW) stoichiometric QAHI/s-wave superconductor heterostructure to realize chiral TSC. Such design benefits an atomically flat and chemically pristine interface, and its layered structure naturely enables the controlling of the electronic structure and topological properties by electric field. Specifically, we consider the nondoped QAHI TbCl~\cite{zhong20255d} and the experimentally identified s-wave superconductor ZrNCl~\cite{ye2010liquid,saito2015metallic,nakagawa2021gate}. First-principles calculations reveal that the band inversion of TbCl is preserved in the heterostructure, providing the topological band structure. Strikingly, the spontaneous charge transfer from TbCl to ZrNCl provides electron carriers into ZrNCl layer and thus triggers the superconductivity in the heterostructure, as confirmed by the electron–phonon coupling calculation. Furthermore, applying electric field can tune the Fermi surface and the carrier density, thus can modulate the topology of the superconductivity. Through the BdG Chern number calculations, we uncover the electric-field-driven topological phase transition from \(|\mathcal{N}|=2\) to the \(|\mathcal{N}|=1\) TSC that hosts only one chiral edge Majorana mode. These results establish TbCl/ZrNCl as a highly promising platform for electric-field-controlled realization and manipulation of chiral topological superconductivity and MZMs.

%\section{METHODS}
\textit{Methods}---First-principles calculations were performed within density functional theory (DFT) using the projector-augmented-wave (PAW) method implemented in the Vienna \textit{Ab initio} Simulation Package (VASP)~\cite{blochl1994projector,kresse1996efficient,kresse1999ultrasoft}. The plane-wave energy cutoff was set to 550~eV, and a $12\times12\times1$ Monkhorst--Pack $k$-point mesh was adopted. The Perdew--Burke--Ernzerhof (PBE) exchange-correlation functional~\cite{perdew1996generalized} was employed in combination with the DFT+\(U\) approach~\cite{dudarev1998electron} to treat the localized Tb-\(4f\) electrons with $U=8$ eV. The structural optimization of the heterostructure was carried out with the DFT-D3 correction, using a 15~\AA{} vacuum layer and a force convergence threshold of 0.01~eV/\AA{}~\cite{grimme2010consistent}. Molecular dynamics simulations were performed at 300~K for 9~ps. SOC was included in all electronic-structure and topological calculations. Phonon dispersion and electron--phonon coupling calculations were performed within the density-functional perturbation theory (DFPT) framework using Quantum ESPRESSO and the EPW package, respectively~\cite{giannozzi2009quantum,giustino2007electron,ponce2016epw}. The BdG quasiparticle spectrum and Wilson-loop spectrum were calculated using the WannierTools package based on a tight-binding Hamiltonian constructed from maximally localized Wannier functions generated by Wannier90~\cite{mostofi2014updated,wu2018wanniertools,hu2025numerical}.

\begin{figure}[t]
	\centering
	\includegraphics[width=0.48\textwidth]{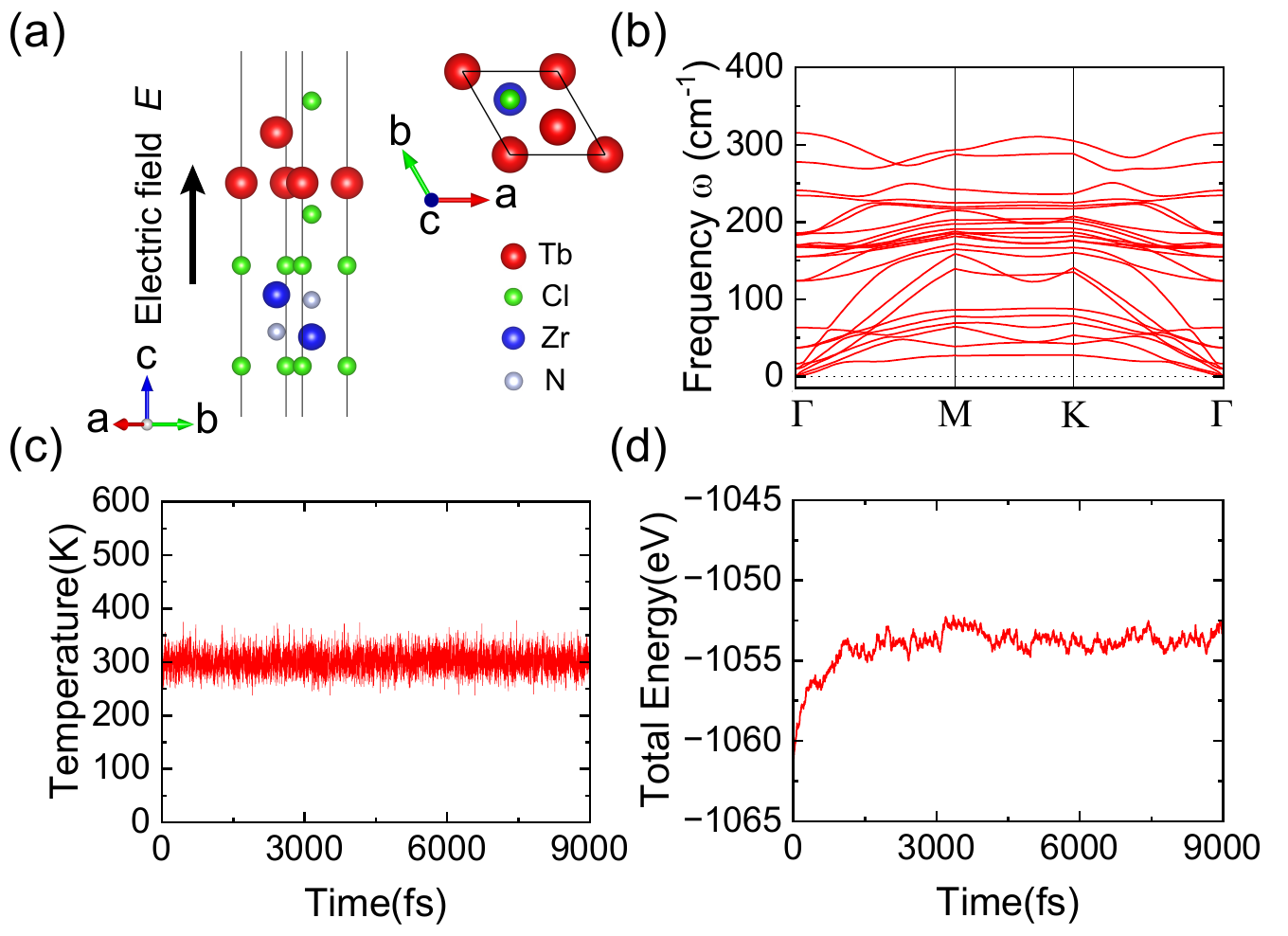}
	\caption{(a) Side and top views of the TbCl/ZrNCl heterostructure. The black arrow denotes the direction of the applied electric field. (b) Phonon spectrum of the TbCl/ZrNCl heterostructure. (c-d) Molecular dynamics evolution of the temperature and total energy at $T=300$ K, respectively.}
	\label{fig1}
\end{figure}

%\section{RESULTS}
%\subsection{Interface charge transfer induced superconductivity in TbCl/ZrNCl heterostructure}
\textit{Interface charge-transfer-induced superconductivity}---Monolayer TbCl and ZrNCl both adopt trigonal structure with space group \(P\bar{3}m1\) (No.~164), as shown in Fig.~\ref{fig1}(a). Their in-plane lattice constants are \(a_{\mathrm{TbCl}}=3.787\)~\AA{} and \(a_{\mathrm{ZrNCl}}=3.606\)~\AA{}, respectively, corresponding to a lattice mismatch of \(4.90\%\). This relatively modest mismatch permits the construction of a commensurate TbCl/ZrNCl heterostructure. We construct six stacking configurations (see Supplemental Material) and calculate the binding energy, which is defined as
\begin{equation}
	E_b=E_{\mathrm{TbCl/ZrNCl}}-E_{\mathrm{TbCl}}-E_{\mathrm{ZrNCl}},
	\label{eq:binding}
\end{equation}
where \(E_{\mathrm{TbCl/ZrNCl}}\) is the total energy of the heterostructure, \(E_{\mathrm{TbCl}}\) and \(E_{\mathrm{ZrNCl}}\) are the total energies of the isolated TbCl and ZrNCl monolayers, respectively. As illustrated in Table~\ref{tab:stacking}, the stacking configuration (d) (also shown in the left side of Fig.~\ref{fig1}(a)) exhibits the lowest binding energy of $E_b = -188.02$~meV per unit cell, and possesses the optimized in-plane lattice constant of $a = 3.644$~\AA{} and an interlayer distance of $3.08$~\AA{}.

\begin{table}[t]
	\caption{Binding energies $E_b$, interlayer distances $d$,
		and in-plane lattice constants $a$ of six stacking
		configurations (see Supplemental Material) of the TbCl/ZrNCl heterostructure.}
	\label{tab:stacking}
	\scriptsize
	\setlength{\tabcolsep}{2.5pt}
	\begin{ruledtabular}
		\begin{tabular}{ccccccc}
			Config. & (a) & (b) & (c) & (d) & (e) & (f) \\
			\hline
			\rule{0pt}{2.8ex}$E_b$ (meV)
			& $-177.04$ & $-180.69$ & $-177.11$ & $-188.02$ & $-137.68$ & $-138.16$ \\
			$d$ (\AA)
			& $2.98$ & $3.02$ & $2.95$ & $3.08$ & $3.47$ & $3.48$ \\
			$a$ (\AA)
			& $3.647$ & $3.646$ & $3.647$ & $3.644$ & $3.646$ & $3.645$ \\
		\end{tabular}
	\end{ruledtabular}
\end{table}

As shown in Fig.~\ref{fig1}(b), the phonon dispersion exhibits no imaginary frequencies along the high-symmetry path, confirming the structural stability of the TbCl/ZrNCl heterostructure. We further perform molecular dynamics simulations at 300~K for 9~ps, as shown in Figs.~\ref{fig1}(c) and \ref{fig1}(d). The temperature fluctuates around the target value, while the total energy exhibits bounded fluctuations without appreciable drift after an initial equilibration period, supporting the dynamical stability of the heterostructure at room temperature.

\begin{figure}[htbp]
	\centering
	\includegraphics[width=0.48\textwidth]{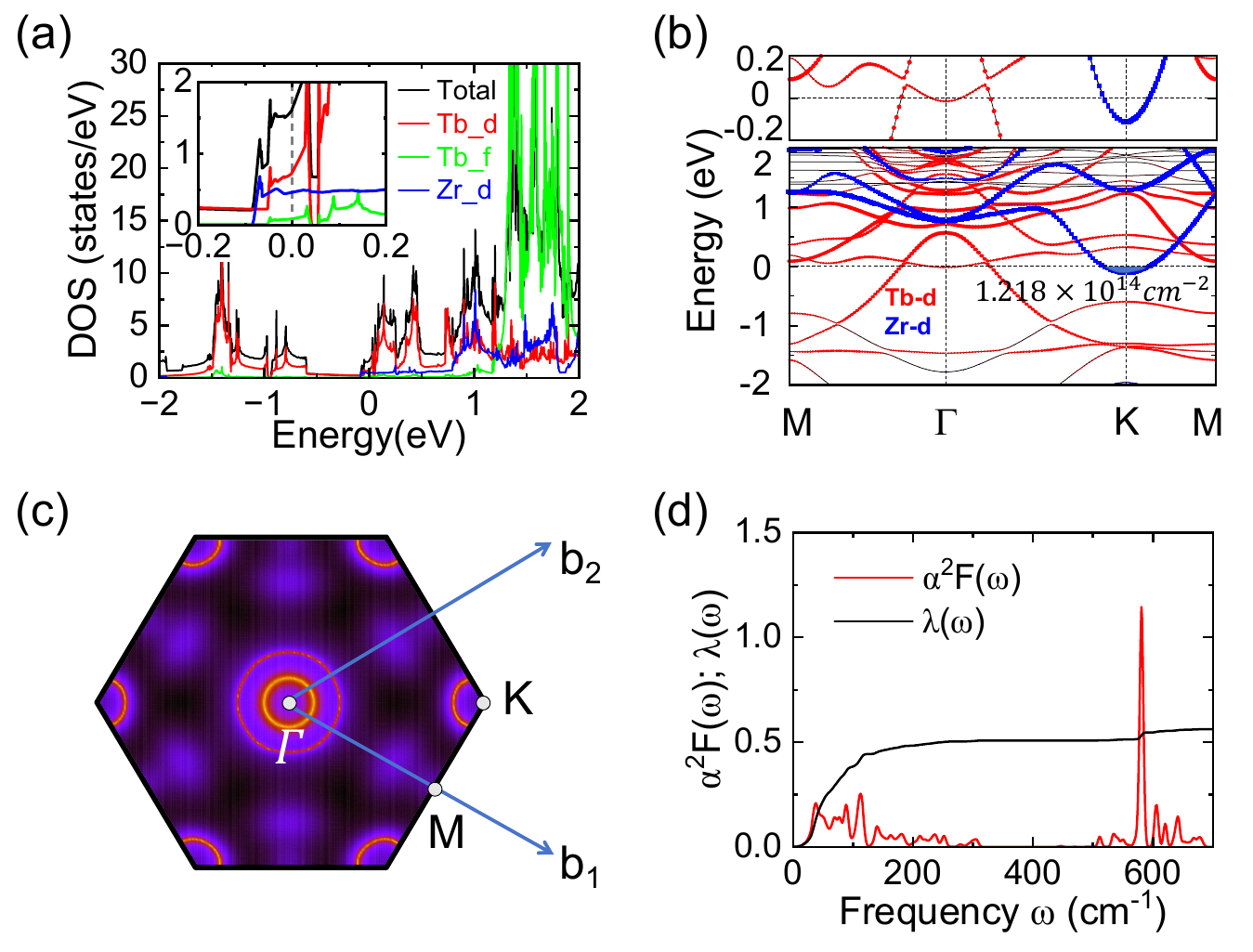}
	\caption{(a) Total and orbital-resolved DOS of the TbCl/ZrNCl heterostructure. (b) Orbital-projected band structure. The ZrNCl-derived band exhibits a carrier density of $1.218\times10^{14}$ cm$^{-2}$. The upper panel shows the enlarged band structure near the Fermi level. (c) Fermi surface in the first Brillouin zone. (d) Eliashberg spectral function $\alpha^2F(\omega)$ and accumulated electron--phonon coupling constant $\lambda(\omega)$.}
	\label{fig2}
\end{figure}

We next investigate the electronic structure of the TbCl/ZrNCl heterostructure in the ferromagnetic configuration of TbCl layer, with the magnetic momentum determined to be 6.4 $\mu_B$/Tb along z direction, consistent with Ref~\cite{zhong20255d}. As shown in Fig.~\ref{fig2}(a), the total and orbital-resolved densities of states (DOS) exhibit finite spectral weight at the Fermi level, indicating the metallic nature of the heterostructure. The low-energy states are predominantly derived from Tb-\(d\) and Zr-\(d\) orbitals, whereas Tb-\(f\) states lie largely away from the Fermi level, consistent with their behavior in previous calculations of isolated TbCl~\cite{zhong20255d}. The orbital-projected band structure in Fig.~\ref{fig2}(b) reveals that the low-energy bands preserve distinct layer-resolved dispersions, with only weak hybridization between Tb-\(d\) and Zr-\(d\) states near the Fermi level. It is noteworthy that the characteristic band inversion and associated QAH behavior reported for the isolated TbCl layer in Ref.~\cite{zhong20255d} remain intact in the heterostructure. The most striking feature in Fig.~\ref{fig2}(b) is that the conduction band of ZrNCl crosses the Fermi level, in sharp contrast to the insulating nature of isolated monolayer ZrNCl~\cite{yun2017two}. Meanwhile, the topological gap of TbCl shifts upward about 78 meV, moving it above the Fermi level. These opposite shifts indicate interfacial charge transfer between the two materials. As a result, the heterostructure exhibits two spin-polarized Fermi surfaces centered at the \(\Gamma\) point and two spin-degenerate Fermi surfaces around the \(K\) and \(K'\) points, as illustrated in Fig.~\ref{fig2}(c). The latter gives rise to electronic doping of the ZrNCl layer with a carrier density of \(n_{\mathrm{2D}} = 1.218 \times 10^{14}~\mathrm{cm}^{-2}\), as marked in Fig.~\ref{fig2}(b).

Such carrier density falls within the experimentally accessible doping regime where superconductivity has been observed in electron-doped ZrNCl~\cite{ye2010liquid,saito2015metallic,nakagawa2021gate}. This result implies the charge transfer induced superconductivity in the TbCl/ZrNCl heterostructure.
To verify that, we calculate the Eliashberg spectral function $\alpha^2F(\omega)$ and the accumulated electron-phonon coupling constant $\lambda(\omega)$, as shown in Fig.~\ref{fig2}(d) which gives $\lambda=0.55$. The superconducting transition temperature $T_c$ is then estimated using the Allen-Dynes modified McMillan equation~\cite{Giustino2017,AllenDynes1975},
\begin{equation}
	T_c=\frac{\omega_{\log}}{1.2k_B}
	\exp\left[
	-\frac{1.04(1+\lambda)}
	{\lambda(1-0.62\mu^*)-\mu^*}
	\right],
	\label{eq:Tc}
\end{equation}
where $k_B$ is the Boltzmann constant, $\omega_{\log} = 9.49$~meV is the logarithmic average phonon frequency, and $\mu^*$ is the effective Coulomb pseudopotential. Adopting the canonical value $\mu^*=0.10$~\cite{Giustino2017}, the calculated $T_c$ of the TbCl/ZrNCl heterostructure is 2.05~K, indicating the existence of superconductivity without requiring additional adjustment. This leads to the first key conclusion of this work: the TbCl/ZrNCl heterostructure exhibits the charge-transfer-induced superconductivity.
%This value is lower than the experimentally observed $T_c$ in electron-doped ZrNCl, consistent with previous studies suggesting that conventional electron-phonon coupling alone may not fully account for the superconducting pairing strength in this material~\cite{Taguchi2005,Taguchi2006,Taguchi2007}. 

%\subsection{TSC phase transition tuned by electric field}
\textit{TSC phase transition tuned by electric field}---The advantages of coexistent topological band structure and superconductivity make the TbCl/ZrNCl heterostructure a promising platform for realizing TSC. We therefore compute the BdG spectrum and the associated BdG Chern number by taking an \(s\)-wave pairing order parameter \(\Delta = 0.312\) meV, estimated from the calculated \(T_c = 2.05\) K using the weak-coupling BCS relation \(2\Delta/(k_B T_c) \simeq 3.53\). As shown in Fig.~\ref{fig4}(a--b), the calculated BdG Chern number is $\mathcal{N} = 2$, corresponding to a TSC with two chiral Majorana edge modes. However, such double edge modes can hybridize and are not robust for MZM manipulation, motivating us to tune the heterostructure into $\mathcal{N} = 1$ TSC phase. To achieve such target, the number of the spin-polarized Fermi surface around $\Gamma$ point must be reduced to one~\cite{qi2010chiral}. Fortunately, the vdW structure is beneficial to tune the Fermi surface by an external electric field. We therefore apply a perpendicular electric field to the TbCl/ZrNCl heterostructure, as schematically illustrated in Fig.~\ref{fig1}(a), to tune the Fermiology and TSC phase.

%As discussed above, the electronic structure features two TbCl-derived Fermi pockets around the \(\Gamma\) point [Fig.~\ref{fig2}(c)]. This is consistent with the QAH/\(s\)-wave-superconductor model, which predicts an \(\mathcal{N}=2\) phase for \(m<-\sqrt{\mu^2+\Delta^2}\), where \(m\), \(\mu\), and \(\Delta\) denote the QAH mass, chemical potential, and superconducting pairing potential, respectively. Although this phase is topologically nontrivial, its two chiral Majorana edge modes are topologically equivalent to a single chiral complex-fermion channel. Of particular interest is the possibility of realizing an \(\mathcal{N}=1\) chiral topological superconducting phase. 

\begin{figure}[tb!]
	\centering
	\includegraphics[width=0.48\textwidth]{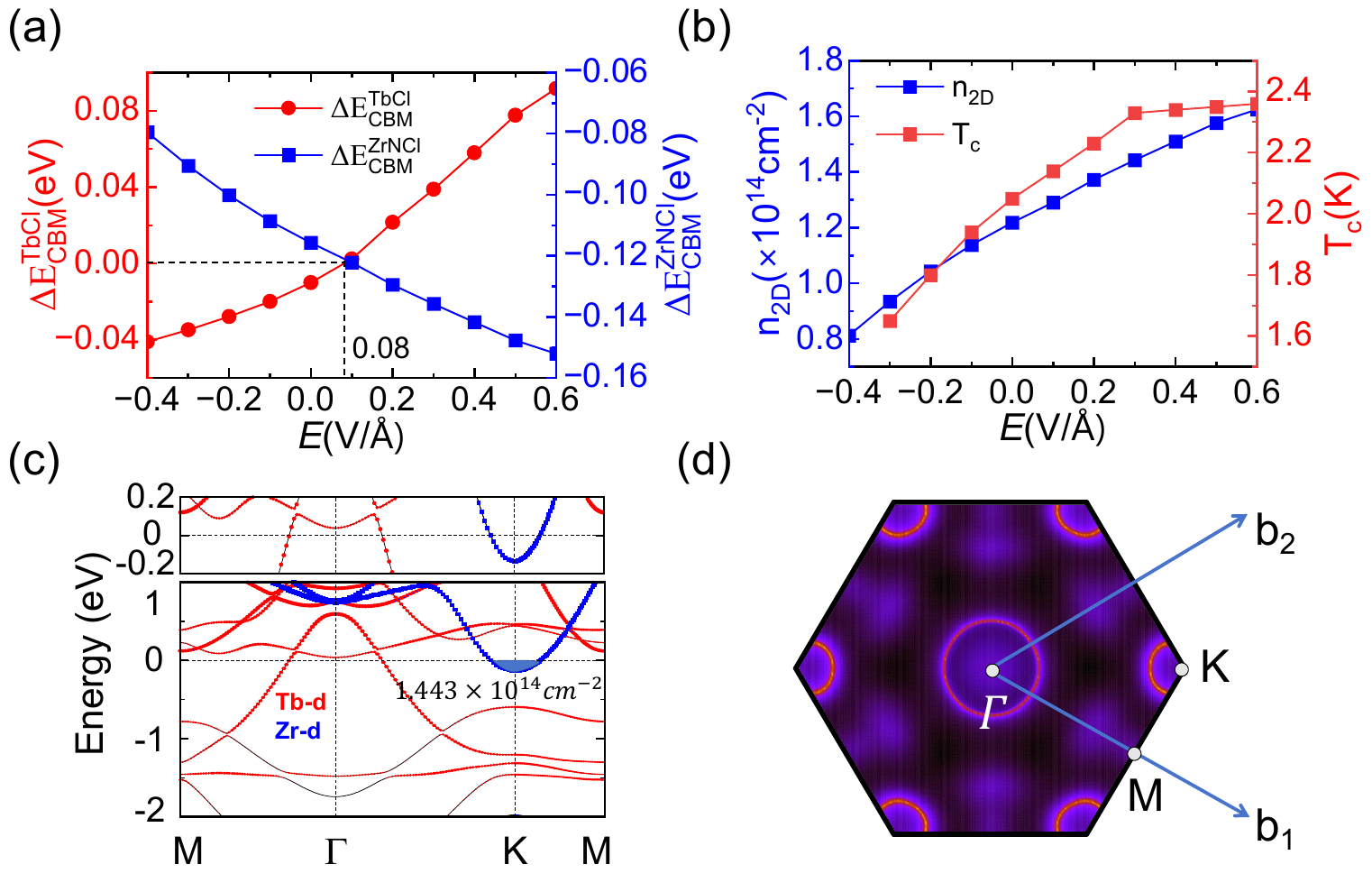}
	\caption{(a) Evolution of $\Delta \mathrm{E}_{\mathrm{CBM}}^{\mathrm{TbCl}}$ and $\Delta \mathrm{E}_{\mathrm{CBM}}^{\mathrm{ZrNCl}}$ as functions of the electric field $E$. (b) 2D carrier density $n_{\mathrm{2D}}$ in ZrNCl and the calculated superconducting transition temperature $T_c$ as functions of the electric field $E$. (c-d) Orbital-projected band structure and Fermi surface at $E=0.3$ V/\AA.}
	\label{fig3}
\end{figure}

\begin{figure}[tb!]
	\centering
	\includegraphics[width=0.48\textwidth]{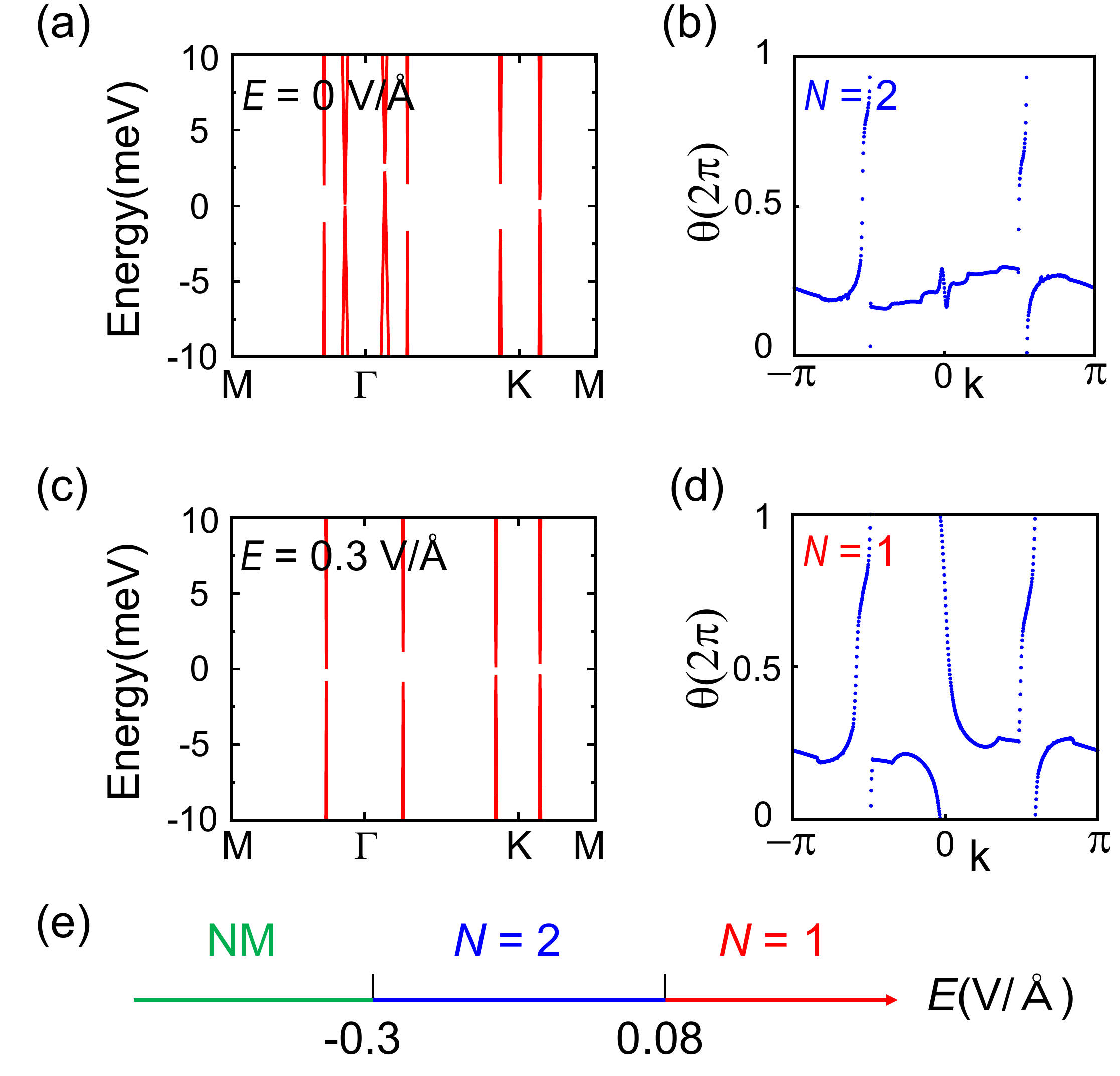}
	\caption{(a),(b) BdG quasiparticle spectrum and Wilson-loop spectrum, respectively, at $E=0$ V/\AA\ with a superconducting pairing amplitude of $\Delta=0.312$ meV. (c),(d) BdG spectrum and Wilson-loop at $E=0.3$ V/\AA, with a superconducting pairing amplitude of $\Delta=0.354$~meV. (e) Electric-field-dependent topological phase diagram, whit non-superconducting (non-SC) phase and the chiral topological superconducting phases with BdG Chern number $\mathcal{N}=2$ and $1$, respectively.}
	\label{fig4}
\end{figure}

Figure~\ref{fig3}(a) shows the evolution of \(\Delta E_{\mathrm{CBM}}^{\mathrm{TbCl}}\) and \(\Delta E_{\mathrm{CBM}}^{\mathrm{ZrNCl}}\), which are defined as the energy offsets between the respective conduction-band minimum (CBM) and the Fermi level. As the electric field increases, \(\Delta E_{\mathrm{CBM}}^{\mathrm{TbCl}}\) increases monotonically, indicating that the TbCl-derived CBM shift upward. Crucially, \(\Delta E_{\mathrm{CBM}}^{\mathrm{TbCl}}\) becomes positive when \(E > 0.08\)~V/\AA{}, signifying that the TbCl-derived conduction band is shifted above the Fermi level. Consequently, the number of Fermi surface near the $\Gamma$ point is reduced to one, suggesting the topological phase transtion between $\mathcal{N} = 2$ and $\mathcal{N} = 1$ phases at \(E = 0.08\)~V/\AA{}.

%Thus, the electric field drives the QAH-related electronic structure across a topological critical point while maintaining superconductivity in the ZrNCl layer, providing the conditions required for an electrically controlled superconducting topological phase transition.

\(\Delta E_{\mathrm{CBM}}^{\mathrm{ZrNCl}}\) in Figure~\ref{fig3}(a) dereases monotonically, indicating that the ZrNCl-derived CBM shift downward with the increased electric field. It indicates that the electric field also influence the charge transfer, and increase the 2D carrier density $n_{\mathrm{2D}}$ in ZrNCl layer, as confirmed by the blue line in Fig.~\ref{fig3}(b). We then calculate the superconducting transition temperature $T_c$ of the TbCl/ZrNCl heterostructure, as shown by the red line in Fig.~\ref{fig3}(b), which also increases monotonically until the electric field reaches \(0.3\)~V/\AA{}, and then becomes saturated. 

Next, we consider a representative parameter \(E=0.3\)~V/\AA{} to exam the TSC phase. The corresponding orbital-projected band structure and Fermi surface are demonstrated in Fig.~\ref{fig3}(c-d), showing a singal pocket at $\Gamma$ point. The electron pockets at $K$ and $K'$ points contribute a carrier density of \(n_{\mathrm{2D}} = 1.443 \times 10^{14}~\mathrm{cm}^{-2}\) in ZrNCl layer. With the calculated $T_c=2.33$~K, the superconducting pairing amplitude is estimated to be $\Delta=0.354$~meV. The resulting BdG quasiparticle spectrum calculated in Fig.~\ref{fig4}(c) exhibits a full superconducting gap. The BdG Chern number is calculated to be $\mathcal{N}=1$, as illustrated in Fig.~\ref{fig4}(d), thus realize a more easily manipulable single MZM. 

Finally, the phase diagram in the electric field space is summarized in Fig.~\ref{fig4}(e). For $E<-0.3$~V/\AA{}, the carrier density is suppressed in the ZrNCl layer, leaving the heterostructure in a non-superconducting (non-SC) state. In the range $-0.3< E<0.08$~V/\AA{}, the system exhibits a chiral TSC phase with $\mathcal{N}=2$. For $E > 0.08$~V/\AA{}, the heterostructure becomes a $\mathcal{N} = 1$ phase that supports a single chiral Majorana edge mode. These results demonstrate that a perpendicular electric field enables the control of superconducting topology in the TbCl/ZrNCl heterostructure.

%\section{CONCLUSION}
\textit{Conclusion}---In summary, we propose the TbCl/ZrNCl vdW heterostructure as a platform for electrically tunable chiral TSC. First-principles calculations demonstrate the dynamical and thermal stability of the heterostructure. The electronic strucutre shows band inversion in TbCl layer and the charge-transfer-induced considerable carrier density in ZrNCl layer, which triggers the supconductivity as confirmed by the electron-phonon coupling calculation. Therefore, TbCl/ZrNCl heterostructure simultaneously hosts topological band structure and superconductivity. Furthermore, the calculations demonstrate that applying an electric field can tune the Fermi surface and carrier density easily, thereby efficiently control the superconducting topology. By calculating the BdG Chern number, the topological phase diagram is established showing the electric field driven transition from $\mathcal{N}=2$ to a $\mathcal{N}=1$ phase, which supports a single chiral Majorana edge mode. These results identify TbCl/ZrNCl as a promising intrinsic QAHI/superconductor heterostructure for electrically controllable chiral TSC and Majorana physics.
\\

\textit{Acknowledgments}---This work was supported by the National Natural Science Foundation of China (Grant Nos. 12274154 and 12404182) and the National Key Research and Development Program of China (Grant No. 2024YFA1611200). The computations were performed on the HPC Platform of Huazhong University of Science and Technology.
\\

\textit{Data availability}---There are no publicly available research data or software supporting this manuscript. Requests for further information or data should be sent to the authors.

%\bibliographystyle{apssamp}
%\bibliography{ref}

\begin{thebibliography}{49}%
\makeatletter
\providecommand \@ifxundefined [1]{%
 \@ifx{#1\undefined}
}%
\providecommand \@ifnum [1]{%
 \ifnum #1\expandafter \@firstoftwo
 \else \expandafter \@secondoftwo
 \fi
}%
\providecommand \@ifx [1]{%
 \ifx #1\expandafter \@firstoftwo
 \else \expandafter \@secondoftwo
 \fi
}%
\providecommand \natexlab [1]{#1}%
\providecommand \enquote  [1]{``#1''}%
\providecommand \bibnamefont  [1]{#1}%
\providecommand \bibfnamefont [1]{#1}%
\providecommand \citenamefont [1]{#1}%
\providecommand \href@noop [0]{\@secondoftwo}%
\providecommand \href [0]{\begingroup \@sanitize@url \@href}%
\providecommand \@href[1]{\@@startlink{#1}\@@href}%
\providecommand \@@href[1]{\endgroup#1\@@endlink}%
\providecommand \@sanitize@url [0]{\catcode `\\12\catcode `\$12\catcode
  `\&12\catcode `\#12\catcode `\^12\catcode `\_12\catcode `\%12\relax}%
\providecommand \@@startlink[1]{}%
\providecommand \@@endlink[0]{}%
\providecommand \url  [0]{\begingroup\@sanitize@url \@url }%
\providecommand \@url [1]{\endgroup\@href {#1}{\urlprefix }}%
\providecommand \urlprefix  [0]{URL }%
\providecommand \Eprint [0]{\href }%
\providecommand \doibase [0]{https://doi.org/}%
\providecommand \selectlanguage [0]{\@gobble}%
\providecommand \bibinfo  [0]{\@secondoftwo}%
\providecommand \bibfield  [0]{\@secondoftwo}%
\providecommand \translation [1]{[#1]}%
\providecommand \BibitemOpen [0]{}%
\providecommand \bibitemStop [0]{}%
\providecommand \bibitemNoStop [0]{.\EOS\space}%
\providecommand \EOS [0]{\spacefactor3000\relax}%
\providecommand \BibitemShut  [1]{\csname bibitem#1\endcsname}%
\let\auto@bib@innerbib\@empty
%</preamble>
\bibitem [{\citenamefont {Read}\ and\ \citenamefont
  {Green}(2000)}]{read2000paired}%
  \BibitemOpen
  \bibfield  {author} {\bibinfo {author} {\bibfnamefont {N.}~\bibnamefont
  {Read}}\ and\ \bibinfo {author} {\bibfnamefont {D.}~\bibnamefont {Green}},\
  }\href@noop {} {\bibfield  {journal} {\bibinfo  {journal} {Physical Review
  B}\ }\textbf {\bibinfo {volume} {61}},\ \bibinfo {pages} {10267} (\bibinfo
  {year} {2000})}\BibitemShut {NoStop}%
\bibitem [{\citenamefont {Kitaev}(2001)}]{kitaev2001unpaired}%
  \BibitemOpen
  \bibfield  {author} {\bibinfo {author} {\bibfnamefont {A.~Y.}\ \bibnamefont
  {Kitaev}},\ }\href@noop {} {\bibfield  {journal} {\bibinfo  {journal}
  {Physics-uspekhi}\ }\textbf {\bibinfo {volume} {44}},\ \bibinfo {pages} {131}
  (\bibinfo {year} {2001})}\BibitemShut {NoStop}%
\bibitem [{\citenamefont {Ivanov}(2001)}]{ivanov2001non}%
  \BibitemOpen
  \bibfield  {author} {\bibinfo {author} {\bibfnamefont {D.~A.}\ \bibnamefont
  {Ivanov}},\ }\href@noop {} {\bibfield  {journal} {\bibinfo  {journal}
  {Physical review letters}\ }\textbf {\bibinfo {volume} {86}},\ \bibinfo
  {pages} {268} (\bibinfo {year} {2001})}\BibitemShut {NoStop}%
\bibitem [{\citenamefont {Nayak}\ \emph {et~al.}(2008)\citenamefont {Nayak},
  \citenamefont {Simon}, \citenamefont {Stern}, \citenamefont {Freedman},\ and\
  \citenamefont {Das~Sarma}}]{nayak2008non}%
  \BibitemOpen
  \bibfield  {author} {\bibinfo {author} {\bibfnamefont {C.}~\bibnamefont
  {Nayak}}, \bibinfo {author} {\bibfnamefont {S.~H.}\ \bibnamefont {Simon}},
  \bibinfo {author} {\bibfnamefont {A.}~\bibnamefont {Stern}}, \bibinfo
  {author} {\bibfnamefont {M.}~\bibnamefont {Freedman}},\ and\ \bibinfo
  {author} {\bibfnamefont {S.}~\bibnamefont {Das~Sarma}},\ }\href@noop {}
  {\bibfield  {journal} {\bibinfo  {journal} {Reviews of Modern Physics}\
  }\textbf {\bibinfo {volume} {80}},\ \bibinfo {pages} {1083} (\bibinfo {year}
  {2008})}\BibitemShut {NoStop}%
\bibitem [{\citenamefont {Alicea}(2012)}]{alicea2012new}%
  \BibitemOpen
  \bibfield  {author} {\bibinfo {author} {\bibfnamefont {J.}~\bibnamefont
  {Alicea}},\ }\href@noop {} {\bibfield  {journal} {\bibinfo  {journal}
  {Reports on progress in physics}\ }\textbf {\bibinfo {volume} {75}},\
  \bibinfo {pages} {076501} (\bibinfo {year} {2012})}\BibitemShut {NoStop}%
\bibitem [{\citenamefont {Beenakker}(2013)}]{beenakker2013search}%
  \BibitemOpen
  \bibfield  {author} {\bibinfo {author} {\bibfnamefont {C.~W.}\ \bibnamefont
  {Beenakker}},\ }\href@noop {} {\bibfield  {journal} {\bibinfo  {journal}
  {Annu. Rev. Condens. Matter Phys.}\ }\textbf {\bibinfo {volume} {4}},\
  \bibinfo {pages} {113} (\bibinfo {year} {2013})}\BibitemShut {NoStop}%
\bibitem [{\citenamefont {Sarma}\ \emph {et~al.}(2015)\citenamefont {Sarma},
  \citenamefont {Freedman},\ and\ \citenamefont {Nayak}}]{sarma2015majorana}%
  \BibitemOpen
  \bibfield  {author} {\bibinfo {author} {\bibfnamefont {S.~D.}\ \bibnamefont
  {Sarma}}, \bibinfo {author} {\bibfnamefont {M.}~\bibnamefont {Freedman}},\
  and\ \bibinfo {author} {\bibfnamefont {C.}~\bibnamefont {Nayak}},\
  }\href@noop {} {\bibfield  {journal} {\bibinfo  {journal} {npj Quantum
  Information}\ }\textbf {\bibinfo {volume} {1}},\ \bibinfo {pages} {15001}
  (\bibinfo {year} {2015})}\BibitemShut {NoStop}%
\bibitem [{\citenamefont {Flensberg}\ \emph {et~al.}(2021)\citenamefont
  {Flensberg}, \citenamefont {von Oppen},\ and\ \citenamefont
  {Stern}}]{flensberg2021engineered}%
  \BibitemOpen
  \bibfield  {author} {\bibinfo {author} {\bibfnamefont {K.}~\bibnamefont
  {Flensberg}}, \bibinfo {author} {\bibfnamefont {F.}~\bibnamefont {von
  Oppen}},\ and\ \bibinfo {author} {\bibfnamefont {A.}~\bibnamefont {Stern}},\
  }\href@noop {} {\bibfield  {journal} {\bibinfo  {journal} {Nature Reviews
  Materials}\ }\textbf {\bibinfo {volume} {6}},\ \bibinfo {pages} {944}
  (\bibinfo {year} {2021})}\BibitemShut {NoStop}%
\bibitem [{\citenamefont {Xu}\ \emph {et~al.}(2016)\citenamefont {Xu},
  \citenamefont {Lian}, \citenamefont {Tang}, \citenamefont {Qi},\ and\
  \citenamefont {Zhang}}]{xu2016topological}%
  \BibitemOpen
  \bibfield  {author} {\bibinfo {author} {\bibfnamefont {G.}~\bibnamefont
  {Xu}}, \bibinfo {author} {\bibfnamefont {B.}~\bibnamefont {Lian}}, \bibinfo
  {author} {\bibfnamefont {P.}~\bibnamefont {Tang}}, \bibinfo {author}
  {\bibfnamefont {X.-L.}\ \bibnamefont {Qi}},\ and\ \bibinfo {author}
  {\bibfnamefont {S.-C.}\ \bibnamefont {Zhang}},\ }\href@noop {} {\bibfield
  {journal} {\bibinfo  {journal} {Physical review letters}\ }\textbf {\bibinfo
  {volume} {117}},\ \bibinfo {pages} {047001} (\bibinfo {year}
  {2016})}\BibitemShut {NoStop}%
\bibitem [{\citenamefont {Wang}\ \emph {et~al.}(2026)\citenamefont {Wang},
  \citenamefont {Zou},\ and\ \citenamefont {Xu}}]{wang2026multiple}%
  \BibitemOpen
  \bibfield  {author} {\bibinfo {author} {\bibfnamefont {X.}~\bibnamefont
  {Wang}}, \bibinfo {author} {\bibfnamefont {J.}~\bibnamefont {Zou}},\ and\
  \bibinfo {author} {\bibfnamefont {G.}~\bibnamefont {Xu}},\ }\href@noop {}
  {\bibfield  {journal} {\bibinfo  {journal} {npj Computational Materials}\ }
  (\bibinfo {year} {2026})}\BibitemShut {NoStop}%
\bibitem [{\citenamefont {Fu}\ and\ \citenamefont
  {Kane}(2008)}]{fu2008superconducting}%
  \BibitemOpen
  \bibfield  {author} {\bibinfo {author} {\bibfnamefont {L.}~\bibnamefont
  {Fu}}\ and\ \bibinfo {author} {\bibfnamefont {C.~L.}\ \bibnamefont {Kane}},\
  }\href@noop {} {\bibfield  {journal} {\bibinfo  {journal} {Physical review
  letters}\ }\textbf {\bibinfo {volume} {100}},\ \bibinfo {pages} {096407}
  (\bibinfo {year} {2008})}\BibitemShut {NoStop}%
\bibitem [{\citenamefont {Lutchyn}\ \emph {et~al.}(2010)\citenamefont
  {Lutchyn}, \citenamefont {Sau},\ and\ \citenamefont
  {Das~Sarma}}]{lutchyn2010majorana}%
  \BibitemOpen
  \bibfield  {author} {\bibinfo {author} {\bibfnamefont {R.~M.}\ \bibnamefont
  {Lutchyn}}, \bibinfo {author} {\bibfnamefont {J.~D.}\ \bibnamefont {Sau}},\
  and\ \bibinfo {author} {\bibfnamefont {S.}~\bibnamefont {Das~Sarma}},\
  }\href@noop {} {\bibfield  {journal} {\bibinfo  {journal} {Physical review
  letters}\ }\textbf {\bibinfo {volume} {105}},\ \bibinfo {pages} {077001}
  (\bibinfo {year} {2010})}\BibitemShut {NoStop}%
\bibitem [{\citenamefont {Hu}\ \emph {et~al.}(2024)\citenamefont {Hu},
  \citenamefont {Yu}, \citenamefont {Luo}, \citenamefont {Pan}, \citenamefont
  {Zou}, \citenamefont {Liu},\ and\ \citenamefont {Xu}}]{hu2024chiral}%
  \BibitemOpen
  \bibfield  {author} {\bibinfo {author} {\bibfnamefont {J.}~\bibnamefont
  {Hu}}, \bibinfo {author} {\bibfnamefont {F.}~\bibnamefont {Yu}}, \bibinfo
  {author} {\bibfnamefont {A.}~\bibnamefont {Luo}}, \bibinfo {author}
  {\bibfnamefont {X.-H.}\ \bibnamefont {Pan}}, \bibinfo {author} {\bibfnamefont
  {J.}~\bibnamefont {Zou}}, \bibinfo {author} {\bibfnamefont {X.}~\bibnamefont
  {Liu}},\ and\ \bibinfo {author} {\bibfnamefont {G.}~\bibnamefont {Xu}},\
  }\href@noop {} {\bibfield  {journal} {\bibinfo  {journal} {Physical Review
  Letters}\ }\textbf {\bibinfo {volume} {132}},\ \bibinfo {pages} {036601}
  (\bibinfo {year} {2024})}\BibitemShut {NoStop}%
\bibitem [{\citenamefont {Oreg}\ \emph {et~al.}(2010)\citenamefont {Oreg},
  \citenamefont {Refael},\ and\ \citenamefont {Von~Oppen}}]{oreg2010helical}%
  \BibitemOpen
  \bibfield  {author} {\bibinfo {author} {\bibfnamefont {Y.}~\bibnamefont
  {Oreg}}, \bibinfo {author} {\bibfnamefont {G.}~\bibnamefont {Refael}},\ and\
  \bibinfo {author} {\bibfnamefont {F.}~\bibnamefont {Von~Oppen}},\ }\href@noop
  {} {\bibfield  {journal} {\bibinfo  {journal} {Physical review letters}\
  }\textbf {\bibinfo {volume} {105}},\ \bibinfo {pages} {177002} (\bibinfo
  {year} {2010})}\BibitemShut {NoStop}%
\bibitem [{\citenamefont {Nadj-Perge}\ \emph {et~al.}(2014)\citenamefont
  {Nadj-Perge}, \citenamefont {Drozdov}, \citenamefont {Li}, \citenamefont
  {Chen}, \citenamefont {Jeon}, \citenamefont {Seo}, \citenamefont {MacDonald},
  \citenamefont {Bernevig},\ and\ \citenamefont
  {Yazdani}}]{nadj2014observation}%
  \BibitemOpen
  \bibfield  {author} {\bibinfo {author} {\bibfnamefont {S.}~\bibnamefont
  {Nadj-Perge}}, \bibinfo {author} {\bibfnamefont {I.~K.}\ \bibnamefont
  {Drozdov}}, \bibinfo {author} {\bibfnamefont {J.}~\bibnamefont {Li}},
  \bibinfo {author} {\bibfnamefont {H.}~\bibnamefont {Chen}}, \bibinfo {author}
  {\bibfnamefont {S.}~\bibnamefont {Jeon}}, \bibinfo {author} {\bibfnamefont
  {J.}~\bibnamefont {Seo}}, \bibinfo {author} {\bibfnamefont {A.~H.}\
  \bibnamefont {MacDonald}}, \bibinfo {author} {\bibfnamefont {B.~A.}\
  \bibnamefont {Bernevig}},\ and\ \bibinfo {author} {\bibfnamefont
  {A.}~\bibnamefont {Yazdani}},\ }\href@noop {} {\bibfield  {journal} {\bibinfo
   {journal} {Science}\ }\textbf {\bibinfo {volume} {346}},\ \bibinfo {pages}
  {602} (\bibinfo {year} {2014})}\BibitemShut {NoStop}%
\bibitem [{\citenamefont {Sato}\ and\ \citenamefont
  {Ando}(2017)}]{sato2017topological}%
  \BibitemOpen
  \bibfield  {author} {\bibinfo {author} {\bibfnamefont {M.}~\bibnamefont
  {Sato}}\ and\ \bibinfo {author} {\bibfnamefont {Y.}~\bibnamefont {Ando}},\
  }\href@noop {} {\bibfield  {journal} {\bibinfo  {journal} {Reports on
  Progress in Physics}\ }\textbf {\bibinfo {volume} {80}},\ \bibinfo {pages}
  {076501} (\bibinfo {year} {2017})}\BibitemShut {NoStop}%
\bibitem [{\citenamefont {Qi}\ \emph {et~al.}(2010)\citenamefont {Qi},
  \citenamefont {Hughes},\ and\ \citenamefont {Zhang}}]{qi2010chiral}%
  \BibitemOpen
  \bibfield  {author} {\bibinfo {author} {\bibfnamefont {X.-L.}\ \bibnamefont
  {Qi}}, \bibinfo {author} {\bibfnamefont {T.~L.}\ \bibnamefont {Hughes}},\
  and\ \bibinfo {author} {\bibfnamefont {S.-C.}\ \bibnamefont {Zhang}},\
  }\href@noop {} {\bibfield  {journal} {\bibinfo  {journal} {Physical Review
  B—Condensed Matter and Materials Physics}\ }\textbf {\bibinfo {volume}
  {82}},\ \bibinfo {pages} {184516} (\bibinfo {year} {2010})}\BibitemShut
  {NoStop}%
\bibitem [{\citenamefont {Wang}\ \emph {et~al.}(2015)\citenamefont {Wang},
  \citenamefont {Zhou}, \citenamefont {Lian},\ and\ \citenamefont
  {Zhang}}]{wang2015chiral}%
  \BibitemOpen
  \bibfield  {author} {\bibinfo {author} {\bibfnamefont {J.}~\bibnamefont
  {Wang}}, \bibinfo {author} {\bibfnamefont {Q.}~\bibnamefont {Zhou}}, \bibinfo
  {author} {\bibfnamefont {B.}~\bibnamefont {Lian}},\ and\ \bibinfo {author}
  {\bibfnamefont {S.-C.}\ \bibnamefont {Zhang}},\ }\href@noop {} {\bibfield
  {journal} {\bibinfo  {journal} {Physical Review B}\ }\textbf {\bibinfo
  {volume} {92}},\ \bibinfo {pages} {064520} (\bibinfo {year}
  {2015})}\BibitemShut {NoStop}%
\bibitem [{\citenamefont {Schnyder}\ \emph {et~al.}(2008)\citenamefont
  {Schnyder}, \citenamefont {Ryu}, \citenamefont {Furusaki},\ and\
  \citenamefont {Ludwig}}]{schnyder2008classification}%
  \BibitemOpen
  \bibfield  {author} {\bibinfo {author} {\bibfnamefont {A.~P.}\ \bibnamefont
  {Schnyder}}, \bibinfo {author} {\bibfnamefont {S.}~\bibnamefont {Ryu}},
  \bibinfo {author} {\bibfnamefont {A.}~\bibnamefont {Furusaki}},\ and\
  \bibinfo {author} {\bibfnamefont {A.~W.}\ \bibnamefont {Ludwig}},\
  }\href@noop {} {\bibfield  {journal} {\bibinfo  {journal} {Physical Review
  B—Condensed Matter and Materials Physics}\ }\textbf {\bibinfo {volume}
  {78}},\ \bibinfo {pages} {195125} (\bibinfo {year} {2008})}\BibitemShut
  {NoStop}%
\bibitem [{\citenamefont {H{\"o}gl}\ \emph {et~al.}(2020)\citenamefont
  {H{\"o}gl}, \citenamefont {Frank}, \citenamefont {Kochan}, \citenamefont
  {Gmitra},\ and\ \citenamefont {Fabian}}]{hogl2020chiral}%
  \BibitemOpen
  \bibfield  {author} {\bibinfo {author} {\bibfnamefont {P.}~\bibnamefont
  {H{\"o}gl}}, \bibinfo {author} {\bibfnamefont {T.}~\bibnamefont {Frank}},
  \bibinfo {author} {\bibfnamefont {D.}~\bibnamefont {Kochan}}, \bibinfo
  {author} {\bibfnamefont {M.}~\bibnamefont {Gmitra}},\ and\ \bibinfo {author}
  {\bibfnamefont {J.}~\bibnamefont {Fabian}},\ }\href@noop {} {\bibfield
  {journal} {\bibinfo  {journal} {Physical Review B}\ }\textbf {\bibinfo
  {volume} {101}},\ \bibinfo {pages} {245441} (\bibinfo {year}
  {2020})}\BibitemShut {NoStop}%
\bibitem [{\citenamefont {Lian}\ \emph {et~al.}(2018)\citenamefont {Lian},
  \citenamefont {Sun}, \citenamefont {Vaezi}, \citenamefont {Qi},\ and\
  \citenamefont {Zhang}}]{lian2018topological}%
  \BibitemOpen
  \bibfield  {author} {\bibinfo {author} {\bibfnamefont {B.}~\bibnamefont
  {Lian}}, \bibinfo {author} {\bibfnamefont {X.-Q.}\ \bibnamefont {Sun}},
  \bibinfo {author} {\bibfnamefont {A.}~\bibnamefont {Vaezi}}, \bibinfo
  {author} {\bibfnamefont {X.-L.}\ \bibnamefont {Qi}},\ and\ \bibinfo {author}
  {\bibfnamefont {S.-C.}\ \bibnamefont {Zhang}},\ }\href@noop {} {\bibfield
  {journal} {\bibinfo  {journal} {Proceedings of the National Academy of
  Sciences}\ }\textbf {\bibinfo {volume} {115}},\ \bibinfo {pages} {10938}
  (\bibinfo {year} {2018})}\BibitemShut {NoStop}%
\bibitem [{\citenamefont {Beenakker}\ \emph {et~al.}(2019)\citenamefont
  {Beenakker}, \citenamefont {Baireuther}, \citenamefont {Herasymenko},
  \citenamefont {Adagideli}, \citenamefont {Wang},\ and\ \citenamefont
  {Akhmerov}}]{beenakker2019deterministic}%
  \BibitemOpen
  \bibfield  {author} {\bibinfo {author} {\bibfnamefont {C.}~\bibnamefont
  {Beenakker}}, \bibinfo {author} {\bibfnamefont {P.}~\bibnamefont
  {Baireuther}}, \bibinfo {author} {\bibfnamefont {Y.}~\bibnamefont
  {Herasymenko}}, \bibinfo {author} {\bibfnamefont {I.}~\bibnamefont
  {Adagideli}}, \bibinfo {author} {\bibfnamefont {L.}~\bibnamefont {Wang}},\
  and\ \bibinfo {author} {\bibfnamefont {A.}~\bibnamefont {Akhmerov}},\
  }\href@noop {} {\bibfield  {journal} {\bibinfo  {journal} {Physical review
  letters}\ }\textbf {\bibinfo {volume} {122}},\ \bibinfo {pages} {146803}
  (\bibinfo {year} {2019})}\BibitemShut {NoStop}%
\bibitem [{\citenamefont {Huang}\ \emph {et~al.}(2018)\citenamefont {Huang},
  \citenamefont {Setiawan},\ and\ \citenamefont {Sau}}]{huang2018disorder}%
  \BibitemOpen
  \bibfield  {author} {\bibinfo {author} {\bibfnamefont {Y.}~\bibnamefont
  {Huang}}, \bibinfo {author} {\bibfnamefont {F.}~\bibnamefont {Setiawan}},\
  and\ \bibinfo {author} {\bibfnamefont {J.~D.}\ \bibnamefont {Sau}},\
  }\href@noop {} {\bibfield  {journal} {\bibinfo  {journal} {Physical Review
  B}\ }\textbf {\bibinfo {volume} {97}},\ \bibinfo {pages} {100501} (\bibinfo
  {year} {2018})}\BibitemShut {NoStop}%
\bibitem [{\citenamefont {Kayyalha}\ \emph {et~al.}(2020)\citenamefont
  {Kayyalha}, \citenamefont {Xiao}, \citenamefont {Zhang}, \citenamefont
  {Shin}, \citenamefont {Jiang}, \citenamefont {Wang}, \citenamefont {Zhao},
  \citenamefont {Xiao}, \citenamefont {Zhang}, \citenamefont {Fijalkowski}
  \emph {et~al.}}]{kayyalha2020absence}%
  \BibitemOpen
  \bibfield  {author} {\bibinfo {author} {\bibfnamefont {M.}~\bibnamefont
  {Kayyalha}}, \bibinfo {author} {\bibfnamefont {D.}~\bibnamefont {Xiao}},
  \bibinfo {author} {\bibfnamefont {R.}~\bibnamefont {Zhang}}, \bibinfo
  {author} {\bibfnamefont {J.}~\bibnamefont {Shin}}, \bibinfo {author}
  {\bibfnamefont {J.}~\bibnamefont {Jiang}}, \bibinfo {author} {\bibfnamefont
  {F.}~\bibnamefont {Wang}}, \bibinfo {author} {\bibfnamefont {Y.-F.}\
  \bibnamefont {Zhao}}, \bibinfo {author} {\bibfnamefont {R.}~\bibnamefont
  {Xiao}}, \bibinfo {author} {\bibfnamefont {L.}~\bibnamefont {Zhang}},
  \bibinfo {author} {\bibfnamefont {K.~M.}\ \bibnamefont {Fijalkowski}}, \emph
  {et~al.},\ }\href@noop {} {\bibfield  {journal} {\bibinfo  {journal}
  {Science}\ }\textbf {\bibinfo {volume} {367}},\ \bibinfo {pages} {64}
  (\bibinfo {year} {2020})}\BibitemShut {NoStop}%
\bibitem [{\citenamefont {Uday}\ \emph {et~al.}(2025)\citenamefont {Uday},
  \citenamefont {Lippertz}, \citenamefont {Bhujel}, \citenamefont {Taskin},\
  and\ \citenamefont {Ando}}]{uday2025non}%
  \BibitemOpen
  \bibfield  {author} {\bibinfo {author} {\bibfnamefont {A.}~\bibnamefont
  {Uday}}, \bibinfo {author} {\bibfnamefont {G.}~\bibnamefont {Lippertz}},
  \bibinfo {author} {\bibfnamefont {B.}~\bibnamefont {Bhujel}}, \bibinfo
  {author} {\bibfnamefont {A.~A.}\ \bibnamefont {Taskin}},\ and\ \bibinfo
  {author} {\bibfnamefont {Y.}~\bibnamefont {Ando}},\ }\href@noop {} {\bibfield
   {journal} {\bibinfo  {journal} {Physical Review B}\ }\textbf {\bibinfo
  {volume} {111}},\ \bibinfo {pages} {035440} (\bibinfo {year}
  {2025})}\BibitemShut {NoStop}%
\bibitem [{\citenamefont {Shen}\ \emph {et~al.}(2020)\citenamefont {Shen},
  \citenamefont {Lyu}, \citenamefont {Gao}, \citenamefont {Xie}, \citenamefont
  {Chen}, \citenamefont {Cho}, \citenamefont {Atanov}, \citenamefont {Chen},
  \citenamefont {Liu}, \citenamefont {Hu} \emph
  {et~al.}}]{shen2020spectroscopic}%
  \BibitemOpen
  \bibfield  {author} {\bibinfo {author} {\bibfnamefont {J.}~\bibnamefont
  {Shen}}, \bibinfo {author} {\bibfnamefont {J.}~\bibnamefont {Lyu}}, \bibinfo
  {author} {\bibfnamefont {J.~Z.}\ \bibnamefont {Gao}}, \bibinfo {author}
  {\bibfnamefont {Y.-M.}\ \bibnamefont {Xie}}, \bibinfo {author} {\bibfnamefont
  {C.-Z.}\ \bibnamefont {Chen}}, \bibinfo {author} {\bibfnamefont {C.-w.}\
  \bibnamefont {Cho}}, \bibinfo {author} {\bibfnamefont {O.}~\bibnamefont
  {Atanov}}, \bibinfo {author} {\bibfnamefont {Z.}~\bibnamefont {Chen}},
  \bibinfo {author} {\bibfnamefont {K.}~\bibnamefont {Liu}}, \bibinfo {author}
  {\bibfnamefont {Y.~J.}\ \bibnamefont {Hu}}, \emph {et~al.},\ }\href@noop {}
  {\bibfield  {journal} {\bibinfo  {journal} {Proceedings of the National
  Academy of Sciences}\ }\textbf {\bibinfo {volume} {117}},\ \bibinfo {pages}
  {238} (\bibinfo {year} {2020})}\BibitemShut {NoStop}%
\bibitem [{\citenamefont {Uday}\ \emph {et~al.}(2024)\citenamefont {Uday},
  \citenamefont {Lippertz}, \citenamefont {Moors}, \citenamefont {Legg},
  \citenamefont {Joris}, \citenamefont {Bliesener}, \citenamefont {Pereira},
  \citenamefont {Taskin},\ and\ \citenamefont {Ando}}]{uday2024induced}%
  \BibitemOpen
  \bibfield  {author} {\bibinfo {author} {\bibfnamefont {A.}~\bibnamefont
  {Uday}}, \bibinfo {author} {\bibfnamefont {G.}~\bibnamefont {Lippertz}},
  \bibinfo {author} {\bibfnamefont {K.}~\bibnamefont {Moors}}, \bibinfo
  {author} {\bibfnamefont {H.~F.}\ \bibnamefont {Legg}}, \bibinfo {author}
  {\bibfnamefont {R.}~\bibnamefont {Joris}}, \bibinfo {author} {\bibfnamefont
  {A.}~\bibnamefont {Bliesener}}, \bibinfo {author} {\bibfnamefont {L.~M.}\
  \bibnamefont {Pereira}}, \bibinfo {author} {\bibfnamefont {A.}~\bibnamefont
  {Taskin}},\ and\ \bibinfo {author} {\bibfnamefont {Y.}~\bibnamefont {Ando}},\
  }\href@noop {} {\bibfield  {journal} {\bibinfo  {journal} {Nature physics}\
  }\textbf {\bibinfo {volume} {20}},\ \bibinfo {pages} {1589} (\bibinfo {year}
  {2024})}\BibitemShut {NoStop}%
\bibitem [{\citenamefont {Liu}\ and\ \citenamefont
  {Hesjedal}(2023)}]{liu2023magnetic}%
  \BibitemOpen
  \bibfield  {author} {\bibinfo {author} {\bibfnamefont {J.}~\bibnamefont
  {Liu}}\ and\ \bibinfo {author} {\bibfnamefont {T.}~\bibnamefont {Hesjedal}},\
  }\href@noop {} {\bibfield  {journal} {\bibinfo  {journal} {Advanced
  Materials}\ }\textbf {\bibinfo {volume} {35}},\ \bibinfo {pages} {2102427}
  (\bibinfo {year} {2023})}\BibitemShut {NoStop}%
\bibitem [{\citenamefont {Qi}\ \emph {et~al.}(2020)\citenamefont {Qi},
  \citenamefont {Liu}, \citenamefont {Chang}, \citenamefont {Gao},
  \citenamefont {Han},\ and\ \citenamefont {Qiao}}]{qi2020origin}%
  \BibitemOpen
  \bibfield  {author} {\bibinfo {author} {\bibfnamefont {S.}~\bibnamefont
  {Qi}}, \bibinfo {author} {\bibfnamefont {Z.}~\bibnamefont {Liu}}, \bibinfo
  {author} {\bibfnamefont {M.}~\bibnamefont {Chang}}, \bibinfo {author}
  {\bibfnamefont {R.}~\bibnamefont {Gao}}, \bibinfo {author} {\bibfnamefont
  {Y.}~\bibnamefont {Han}},\ and\ \bibinfo {author} {\bibfnamefont
  {Z.}~\bibnamefont {Qiao}},\ }\href@noop {} {\bibfield  {journal} {\bibinfo
  {journal} {Physical Review B}\ }\textbf {\bibinfo {volume} {101}},\ \bibinfo
  {pages} {241407} (\bibinfo {year} {2020})}\BibitemShut {NoStop}%
\bibitem [{\citenamefont {Tagay}\ \emph {et~al.}(2024)\citenamefont {Tagay},
  \citenamefont {Yi}, \citenamefont {Jain}, \citenamefont {Oh},\ and\
  \citenamefont {Armitage}}]{tagay2024electrodynamics}%
  \BibitemOpen
  \bibfield  {author} {\bibinfo {author} {\bibfnamefont {Z.}~\bibnamefont
  {Tagay}}, \bibinfo {author} {\bibfnamefont {H.~T.}\ \bibnamefont {Yi}},
  \bibinfo {author} {\bibfnamefont {D.}~\bibnamefont {Jain}}, \bibinfo {author}
  {\bibfnamefont {S.}~\bibnamefont {Oh}},\ and\ \bibinfo {author}
  {\bibfnamefont {N.}~\bibnamefont {Armitage}},\ }\href@noop {} {\bibfield
  {journal} {\bibinfo  {journal} {Physical Review B}\ }\textbf {\bibinfo
  {volume} {110}},\ \bibinfo {pages} {L241106} (\bibinfo {year}
  {2024})}\BibitemShut {NoStop}%
\bibitem [{\citenamefont {Zhong}\ \emph {et~al.}(2025)\citenamefont {Zhong},
  \citenamefont {Zhao}, \citenamefont {Zou},\ and\ \citenamefont
  {Xu}}]{zhong20255d}%
  \BibitemOpen
  \bibfield  {author} {\bibinfo {author} {\bibfnamefont {J.}~\bibnamefont
  {Zhong}}, \bibinfo {author} {\bibfnamefont {J.}~\bibnamefont {Zhao}},
  \bibinfo {author} {\bibfnamefont {J.}~\bibnamefont {Zou}},\ and\ \bibinfo
  {author} {\bibfnamefont {G.}~\bibnamefont {Xu}},\ }\href@noop {} {\bibfield
  {journal} {\bibinfo  {journal} {npj Computational Materials}\ }\textbf
  {\bibinfo {volume} {11}},\ \bibinfo {pages} {236} (\bibinfo {year}
  {2025})}\BibitemShut {NoStop}%
\bibitem [{\citenamefont {Ye}\ \emph {et~al.}(2010)\citenamefont {Ye},
  \citenamefont {Inoue}, \citenamefont {Kobayashi}, \citenamefont {Kasahara},
  \citenamefont {Yuan}, \citenamefont {Shimotani},\ and\ \citenamefont
  {Iwasa}}]{ye2010liquid}%
  \BibitemOpen
  \bibfield  {author} {\bibinfo {author} {\bibfnamefont {J.}~\bibnamefont
  {Ye}}, \bibinfo {author} {\bibfnamefont {S.}~\bibnamefont {Inoue}}, \bibinfo
  {author} {\bibfnamefont {K.}~\bibnamefont {Kobayashi}}, \bibinfo {author}
  {\bibfnamefont {Y.}~\bibnamefont {Kasahara}}, \bibinfo {author}
  {\bibfnamefont {H.}~\bibnamefont {Yuan}}, \bibinfo {author} {\bibfnamefont
  {H.}~\bibnamefont {Shimotani}},\ and\ \bibinfo {author} {\bibfnamefont
  {Y.}~\bibnamefont {Iwasa}},\ }\href@noop {} {\bibfield  {journal} {\bibinfo
  {journal} {Nature materials}\ }\textbf {\bibinfo {volume} {9}},\ \bibinfo
  {pages} {125} (\bibinfo {year} {2010})}\BibitemShut {NoStop}%
\bibitem [{\citenamefont {Saito}\ \emph {et~al.}(2015)\citenamefont {Saito},
  \citenamefont {Kasahara}, \citenamefont {Ye}, \citenamefont {Iwasa},\ and\
  \citenamefont {Nojima}}]{saito2015metallic}%
  \BibitemOpen
  \bibfield  {author} {\bibinfo {author} {\bibfnamefont {Y.}~\bibnamefont
  {Saito}}, \bibinfo {author} {\bibfnamefont {Y.}~\bibnamefont {Kasahara}},
  \bibinfo {author} {\bibfnamefont {J.}~\bibnamefont {Ye}}, \bibinfo {author}
  {\bibfnamefont {Y.}~\bibnamefont {Iwasa}},\ and\ \bibinfo {author}
  {\bibfnamefont {T.}~\bibnamefont {Nojima}},\ }\href@noop {} {\bibfield
  {journal} {\bibinfo  {journal} {Science}\ }\textbf {\bibinfo {volume}
  {350}},\ \bibinfo {pages} {409} (\bibinfo {year} {2015})}\BibitemShut
  {NoStop}%
\bibitem [{\citenamefont {Nakagawa}\ \emph {et~al.}(2021)\citenamefont
  {Nakagawa}, \citenamefont {Kasahara}, \citenamefont {Nomoto}, \citenamefont
  {Arita}, \citenamefont {Nojima},\ and\ \citenamefont
  {Iwasa}}]{nakagawa2021gate}%
  \BibitemOpen
  \bibfield  {author} {\bibinfo {author} {\bibfnamefont {Y.}~\bibnamefont
  {Nakagawa}}, \bibinfo {author} {\bibfnamefont {Y.}~\bibnamefont {Kasahara}},
  \bibinfo {author} {\bibfnamefont {T.}~\bibnamefont {Nomoto}}, \bibinfo
  {author} {\bibfnamefont {R.}~\bibnamefont {Arita}}, \bibinfo {author}
  {\bibfnamefont {T.}~\bibnamefont {Nojima}},\ and\ \bibinfo {author}
  {\bibfnamefont {Y.}~\bibnamefont {Iwasa}},\ }\href@noop {} {\bibfield
  {journal} {\bibinfo  {journal} {Science}\ }\textbf {\bibinfo {volume}
  {372}},\ \bibinfo {pages} {190} (\bibinfo {year} {2021})}\BibitemShut
  {NoStop}%
\bibitem [{\citenamefont {Bl{\"o}chl}(1994)}]{blochl1994projector}%
  \BibitemOpen
  \bibfield  {author} {\bibinfo {author} {\bibfnamefont {P.~E.}\ \bibnamefont
  {Bl{\"o}chl}},\ }\href@noop {} {\bibfield  {journal} {\bibinfo  {journal}
  {Physical review B}\ }\textbf {\bibinfo {volume} {50}},\ \bibinfo {pages}
  {17953} (\bibinfo {year} {1994})}\BibitemShut {NoStop}%
\bibitem [{\citenamefont {Kresse}\ and\ \citenamefont
  {Furthm{\"u}ller}(1996)}]{kresse1996efficient}%
  \BibitemOpen
  \bibfield  {author} {\bibinfo {author} {\bibfnamefont {G.}~\bibnamefont
  {Kresse}}\ and\ \bibinfo {author} {\bibfnamefont {J.}~\bibnamefont
  {Furthm{\"u}ller}},\ }\href@noop {} {\bibfield  {journal} {\bibinfo
  {journal} {Physical review B}\ }\textbf {\bibinfo {volume} {54}},\ \bibinfo
  {pages} {11169} (\bibinfo {year} {1996})}\BibitemShut {NoStop}%
\bibitem [{\citenamefont {Kresse}\ and\ \citenamefont
  {Joubert}(1999)}]{kresse1999ultrasoft}%
  \BibitemOpen
  \bibfield  {author} {\bibinfo {author} {\bibfnamefont {G.}~\bibnamefont
  {Kresse}}\ and\ \bibinfo {author} {\bibfnamefont {D.}~\bibnamefont
  {Joubert}},\ }\href@noop {} {\bibfield  {journal} {\bibinfo  {journal}
  {Physical review b}\ }\textbf {\bibinfo {volume} {59}},\ \bibinfo {pages}
  {1758} (\bibinfo {year} {1999})}\BibitemShut {NoStop}%
\bibitem [{\citenamefont {Perdew}\ \emph {et~al.}(1996)\citenamefont {Perdew},
  \citenamefont {Burke},\ and\ \citenamefont
  {Ernzerhof}}]{perdew1996generalized}%
  \BibitemOpen
  \bibfield  {author} {\bibinfo {author} {\bibfnamefont {J.~P.}\ \bibnamefont
  {Perdew}}, \bibinfo {author} {\bibfnamefont {K.}~\bibnamefont {Burke}},\ and\
  \bibinfo {author} {\bibfnamefont {M.}~\bibnamefont {Ernzerhof}},\ }\href@noop
  {} {\bibfield  {journal} {\bibinfo  {journal} {Physical review letters}\
  }\textbf {\bibinfo {volume} {77}},\ \bibinfo {pages} {3865} (\bibinfo {year}
  {1996})}\BibitemShut {NoStop}%
\bibitem [{\citenamefont {Dudarev}\ \emph {et~al.}(1998)\citenamefont
  {Dudarev}, \citenamefont {Botton}, \citenamefont {Savrasov}, \citenamefont
  {Humphreys},\ and\ \citenamefont {Sutton}}]{dudarev1998electron}%
  \BibitemOpen
  \bibfield  {author} {\bibinfo {author} {\bibfnamefont {S.~L.}\ \bibnamefont
  {Dudarev}}, \bibinfo {author} {\bibfnamefont {G.~A.}\ \bibnamefont {Botton}},
  \bibinfo {author} {\bibfnamefont {S.~Y.}\ \bibnamefont {Savrasov}}, \bibinfo
  {author} {\bibfnamefont {C.~J.}\ \bibnamefont {Humphreys}},\ and\ \bibinfo
  {author} {\bibfnamefont {A.~P.}\ \bibnamefont {Sutton}},\ }\href@noop {}
  {\bibfield  {journal} {\bibinfo  {journal} {Physical Review B}\ }\textbf
  {\bibinfo {volume} {57}},\ \bibinfo {pages} {1505} (\bibinfo {year}
  {1998})}\BibitemShut {NoStop}%
\bibitem [{\citenamefont {Grimme}\ \emph {et~al.}(2010)\citenamefont {Grimme},
  \citenamefont {Antony}, \citenamefont {Ehrlich},\ and\ \citenamefont
  {Krieg}}]{grimme2010consistent}%
  \BibitemOpen
  \bibfield  {author} {\bibinfo {author} {\bibfnamefont {S.}~\bibnamefont
  {Grimme}}, \bibinfo {author} {\bibfnamefont {J.}~\bibnamefont {Antony}},
  \bibinfo {author} {\bibfnamefont {S.}~\bibnamefont {Ehrlich}},\ and\ \bibinfo
  {author} {\bibfnamefont {H.}~\bibnamefont {Krieg}},\ }\href@noop {}
  {\bibfield  {journal} {\bibinfo  {journal} {The Journal of chemical physics}\
  }\textbf {\bibinfo {volume} {132}} (\bibinfo {year} {2010})}\BibitemShut
  {NoStop}%
\bibitem [{\citenamefont {Giannozzi}\ \emph {et~al.}(2009)\citenamefont
  {Giannozzi}, \citenamefont {Baroni}, \citenamefont {Bonini}, \citenamefont
  {Calandra}, \citenamefont {Car}, \citenamefont {Cavazzoni}, \citenamefont
  {Ceresoli}, \citenamefont {Chiarotti}, \citenamefont {Cococcioni},
  \citenamefont {Dabo} \emph {et~al.}}]{giannozzi2009quantum}%
  \BibitemOpen
  \bibfield  {author} {\bibinfo {author} {\bibfnamefont {P.}~\bibnamefont
  {Giannozzi}}, \bibinfo {author} {\bibfnamefont {S.}~\bibnamefont {Baroni}},
  \bibinfo {author} {\bibfnamefont {N.}~\bibnamefont {Bonini}}, \bibinfo
  {author} {\bibfnamefont {M.}~\bibnamefont {Calandra}}, \bibinfo {author}
  {\bibfnamefont {R.}~\bibnamefont {Car}}, \bibinfo {author} {\bibfnamefont
  {C.}~\bibnamefont {Cavazzoni}}, \bibinfo {author} {\bibfnamefont
  {D.}~\bibnamefont {Ceresoli}}, \bibinfo {author} {\bibfnamefont {G.~L.}\
  \bibnamefont {Chiarotti}}, \bibinfo {author} {\bibfnamefont {M.}~\bibnamefont
  {Cococcioni}}, \bibinfo {author} {\bibfnamefont {I.}~\bibnamefont {Dabo}},
  \emph {et~al.},\ }\href@noop {} {\bibfield  {journal} {\bibinfo  {journal}
  {Journal of physics: Condensed matter}\ }\textbf {\bibinfo {volume} {21}},\
  \bibinfo {pages} {395502} (\bibinfo {year} {2009})}\BibitemShut {NoStop}%
\bibitem [{\citenamefont {Giustino}\ \emph {et~al.}(2007)\citenamefont
  {Giustino}, \citenamefont {Cohen},\ and\ \citenamefont
  {Louie}}]{giustino2007electron}%
  \BibitemOpen
  \bibfield  {author} {\bibinfo {author} {\bibfnamefont {F.}~\bibnamefont
  {Giustino}}, \bibinfo {author} {\bibfnamefont {M.~L.}\ \bibnamefont
  {Cohen}},\ and\ \bibinfo {author} {\bibfnamefont {S.~G.}\ \bibnamefont
  {Louie}},\ }\href@noop {} {\bibfield  {journal} {\bibinfo  {journal}
  {Physical Review B—Condensed Matter and Materials Physics}\ }\textbf
  {\bibinfo {volume} {76}},\ \bibinfo {pages} {165108} (\bibinfo {year}
  {2007})}\BibitemShut {NoStop}%
\bibitem [{\citenamefont {Ponc{\'e}}\ \emph {et~al.}(2016)\citenamefont
  {Ponc{\'e}}, \citenamefont {Margine}, \citenamefont {Verdi},\ and\
  \citenamefont {Giustino}}]{ponce2016epw}%
  \BibitemOpen
  \bibfield  {author} {\bibinfo {author} {\bibfnamefont {S.}~\bibnamefont
  {Ponc{\'e}}}, \bibinfo {author} {\bibfnamefont {E.~R.}\ \bibnamefont
  {Margine}}, \bibinfo {author} {\bibfnamefont {C.}~\bibnamefont {Verdi}},\
  and\ \bibinfo {author} {\bibfnamefont {F.}~\bibnamefont {Giustino}},\
  }\href@noop {} {\bibfield  {journal} {\bibinfo  {journal} {Computer Physics
  Communications}\ }\textbf {\bibinfo {volume} {209}},\ \bibinfo {pages} {116}
  (\bibinfo {year} {2016})}\BibitemShut {NoStop}%
\bibitem [{\citenamefont {Mostofi}\ \emph {et~al.}(2014)\citenamefont
  {Mostofi}, \citenamefont {Yates}, \citenamefont {Pizzi}, \citenamefont {Lee},
  \citenamefont {Souza}, \citenamefont {Vanderbilt},\ and\ \citenamefont
  {Marzari}}]{mostofi2014updated}%
  \BibitemOpen
  \bibfield  {author} {\bibinfo {author} {\bibfnamefont {A.~A.}\ \bibnamefont
  {Mostofi}}, \bibinfo {author} {\bibfnamefont {J.~R.}\ \bibnamefont {Yates}},
  \bibinfo {author} {\bibfnamefont {G.}~\bibnamefont {Pizzi}}, \bibinfo
  {author} {\bibfnamefont {Y.-S.}\ \bibnamefont {Lee}}, \bibinfo {author}
  {\bibfnamefont {I.}~\bibnamefont {Souza}}, \bibinfo {author} {\bibfnamefont
  {D.}~\bibnamefont {Vanderbilt}},\ and\ \bibinfo {author} {\bibfnamefont
  {N.}~\bibnamefont {Marzari}},\ }\href@noop {} {\bibfield  {journal} {\bibinfo
   {journal} {Computer Physics Communications}\ }\textbf {\bibinfo {volume}
  {185}},\ \bibinfo {pages} {2309} (\bibinfo {year} {2014})}\BibitemShut
  {NoStop}%
\bibitem [{\citenamefont {Wu}\ \emph {et~al.}(2018)\citenamefont {Wu},
  \citenamefont {Zhang}, \citenamefont {Song}, \citenamefont {Troyer},\ and\
  \citenamefont {Soluyanov}}]{wu2018wanniertools}%
  \BibitemOpen
  \bibfield  {author} {\bibinfo {author} {\bibfnamefont {Q.}~\bibnamefont
  {Wu}}, \bibinfo {author} {\bibfnamefont {S.}~\bibnamefont {Zhang}}, \bibinfo
  {author} {\bibfnamefont {H.-F.}\ \bibnamefont {Song}}, \bibinfo {author}
  {\bibfnamefont {M.}~\bibnamefont {Troyer}},\ and\ \bibinfo {author}
  {\bibfnamefont {A.~A.}\ \bibnamefont {Soluyanov}},\ }\href@noop {} {\bibfield
   {journal} {\bibinfo  {journal} {Computer Physics Communications}\ }\textbf
  {\bibinfo {volume} {224}},\ \bibinfo {pages} {405} (\bibinfo {year}
  {2018})}\BibitemShut {NoStop}%
\bibitem [{\citenamefont {Hu}\ \emph {et~al.}(2025)\citenamefont {Hu},
  \citenamefont {Luo}, \citenamefont {Wang}, \citenamefont {Zou}, \citenamefont
  {Wu},\ and\ \citenamefont {Xu}}]{hu2025numerical}%
  \BibitemOpen
  \bibfield  {author} {\bibinfo {author} {\bibfnamefont {J.}~\bibnamefont
  {Hu}}, \bibinfo {author} {\bibfnamefont {A.}~\bibnamefont {Luo}}, \bibinfo
  {author} {\bibfnamefont {Z.}~\bibnamefont {Wang}}, \bibinfo {author}
  {\bibfnamefont {J.}~\bibnamefont {Zou}}, \bibinfo {author} {\bibfnamefont
  {Q.}~\bibnamefont {Wu}},\ and\ \bibinfo {author} {\bibfnamefont
  {G.}~\bibnamefont {Xu}},\ }\href@noop {} {\bibfield  {journal} {\bibinfo
  {journal} {npj Computational Materials}\ }\textbf {\bibinfo {volume} {11}},\
  \bibinfo {pages} {133} (\bibinfo {year} {2025})}\BibitemShut {NoStop}%
\bibitem [{\citenamefont {Yun}\ and\ \citenamefont {Lee}(2017)}]{yun2017two}%
  \BibitemOpen
  \bibfield  {author} {\bibinfo {author} {\bibfnamefont {W.~S.}\ \bibnamefont
  {Yun}}\ and\ \bibinfo {author} {\bibfnamefont {J.~D.}\ \bibnamefont {Lee}},\
  }\href@noop {} {\bibfield  {journal} {\bibinfo  {journal} {Scientific
  reports}\ }\textbf {\bibinfo {volume} {7}},\ \bibinfo {pages} {17330}
  (\bibinfo {year} {2017})}\BibitemShut {NoStop}%
\bibitem [{\citenamefont {Giustino}(2017)}]{Giustino2017}%
  \BibitemOpen
  \bibfield  {author} {\bibinfo {author} {\bibfnamefont {F.}~\bibnamefont
  {Giustino}},\ }\href {https://doi.org/10.1103/RevModPhys.89.015003}
  {\bibfield  {journal} {\bibinfo  {journal} {Rev. Mod. Phys.}\ }\textbf
  {\bibinfo {volume} {89}},\ \bibinfo {pages} {015003} (\bibinfo {year}
  {2017})}\BibitemShut {NoStop}%
\bibitem [{\citenamefont {Allen}\ and\ \citenamefont
  {Dynes}(1975)}]{AllenDynes1975}%
  \BibitemOpen
  \bibfield  {author} {\bibinfo {author} {\bibfnamefont {P.~B.}\ \bibnamefont
  {Allen}}\ and\ \bibinfo {author} {\bibfnamefont {R.~C.}\ \bibnamefont
  {Dynes}},\ }\href {https://doi.org/10.1103/PhysRevB.12.905} {\bibfield
  {journal} {\bibinfo  {journal} {Phys. Rev. B}\ }\textbf {\bibinfo {volume}
  {12}},\ \bibinfo {pages} {905} (\bibinfo {year} {1975})}\BibitemShut
  {NoStop}%
\end{thebibliography}
%apsrev4-2.bst 2019-01-14 (MD) hand-edited version of apsrev4-1.bst
%Control: key (0)
%Control: author (72) initials jnrlst
%Control: editor formatted (1) identically to author
%Control: production of article title (-1) disabled
%Control: page (0) single
%Control: year (1) truncated
%Control: production of eprint (0) enabled
%

\end{document}